\documentclass[sigconf]{acmart}

\setcopyright{none}
\renewcommand\footnotetextcopyrightpermission[1]{}
\acmConference[CIDR'27]{17th Annual Conference on Innovative Data Systems
  Research}{January 24-27, 2027}{Amsterdam, The Netherlands}
\acmYear{2027}
\acmDOI{}
\acmISBN{}

\makeatletter\AtBeginDocument{\g@addto@macro\@mkteasers{\global\setbox\mktitle@bx=\vbox{\unvbox\mktitle@bx\par\vskip 1.2em}}}\makeatother
\AtBeginDocument{\setlength{\textfloatsep}{8pt plus 2pt minus 2pt}}
\AtBeginDocument{\setlength{\intextsep}{8pt plus 2pt minus 2pt}}
\AtBeginDocument{\raggedbottom}
\usepackage{xspace}
\usepackage{tikz}
\usetikzlibrary{shapes.geometric}
\definecolor{eublue}{RGB}{0,51,153}
\definecolor{euyellow}{RGB}{255,204,0}
\newcommand{\euflag}{\raisebox{-0.25ex}{\begin{tikzpicture}[x=1em,y=1em]
  \fill[eublue] (0,0) rectangle (1.5,1);
  \foreach \i in {0,...,11}{\node[star,star points=5,star point ratio=2.4,fill=euyellow,inner sep=0pt,minimum size=0.16em] at ({0.75+0.33*cos(30*\i)},{0.5+0.33*sin(30*\i)}) {};}
\end{tikzpicture}}}

\pdfglyphtounicode{u1D705}{03BA}
\pdfglyphtounicode{u1D707}{03BC}
\begin{document}

\title{MACS: One SSD, Many Places to Compute}

\author{Alberto Lerner}
\affiliation{\institution{Computing Flows}\country{}}
\email{lernera@computingflows.com}
\author{Philippe Bonnet}
\affiliation{\institution{University of Copenhagen}\country{}}
\email{bonnet@di.ku.dk}
\author{Kibin Park}
\affiliation{\institution{Computing Flows}\country{}}
\email{kibin@computingflows.com}
\author{Sangjin Lee}
\affiliation{\institution{Computing Flows}\country{}}
\email{sangjin@computingflows.com}
\renewcommand{\shortauthors}{Lerner, Bonnet, Park, and Lee}

\begin{abstract}
Modern SSDs rely on proprietary controllers that manage data transfers between the host and flash memory.
Storage vendors design these controllers' hardware and firmware to meet performance, endurance, and cost objectives, drawing on a generic understanding of how applications use the device.
This design, of course, leaves the device's internal behavior immutable.
What if, instead, cloud providers and data-system designers could reprogram these controllers to meet the specific requirements of their applications?
What if, beyond managing storage on their behalf, the device could also execute portions of those applications?

This paper presents a vision for a computational SSD architecture that enables this degree of device customization and near-data processing.
Unlike prior approaches that offload processing to a single site, the architecture distributes it across several sites in the SSD.
We call it the Multi-site Architecture for Computational SSDs (MACS).
Each site represents an intermediate step along the data path between flash memory and the host, presenting a distinct opportunity to manipulate data at that stage.
We explain why we selected these sites, how to dimension each to keep pace with the data, and what we learned from our early implementations.
We then outline the research agenda for advancing MACS and discuss its potential to change how data-intensive systems interact with storage devices.

\end{abstract}

\maketitle

{\renewcommand{\thefootnote}{}\renewcommand{\footnoterule}{}\footnotetext{\noindent This paper is published under the Creative Commons Attribution 4.0
  International (CC-BY 4.0) license. Authors reserve their rights to
  disseminate the work on their personal and corporate Web sites with the
  appropriate attribution, provided that you attribute the original work to
  the authors and CIDR 2027. 17th Annual Conference on Innovative Data
  Systems Research (CIDR '27). January 24-27, Amsterdam, The Netherlands.}}

\section{Introduction}

\begin{figure}[t]
  \centering
  \includegraphics[width=\columnwidth]{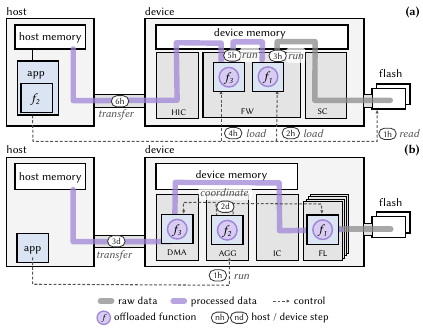}
  \vspace{-9pt}
  \caption{A Parquet-to-Arrow query fragment on two devices.
(a) A standard computational device, where the host must coordinate every step, and offloads can only run as firmware.
(b) MACS, where $f_2$ coordinates from the device and $f_1$ and $f_3$ run along the data path, reducing host involvement and memory accesses.}
  \label{fig:flows}
\end{figure}

Data movement has become a significant bottleneck in modern computer systems, especially for data-intensive applications~\cite{boroumand2018google}.
These applications often move large volumes of data only to apply light computations to it~\cite{vogel2023datapipes,durner2023cloudstorage}.
Researchers have proposed instead to execute part of the computation in the very device that stores the data~\cite{keeton1998idisk,riedel2001active,lerner2020exascale}.
Known as near-data processing~\cite{balasubramonian2014ndp}, this approach has matured to the point of standardization.
Normative bodies such as the Storage Networking Industry Association (SNIA) and NVM Express now define how a computational device loads and executes programs~\cite{snia2022csarch,nvme2023cp}.
In simple terms, a standard computational device provides the host with memory and compute resources close to the data.
The host can use this memory to load data pages from the flash packages, the elements that store data in SSDs.
It can then load and execute a program that takes these pages as input and can produce new pages as output.
At first glance, this model appears powerful.
One can offload computations that would otherwise run on the host and reduce data movement.
On closer examination, however, this model has several limitations.

Consider a query fragment portrayed in Figure~\ref{fig:flows}(a).
It reads a Parquet file ($f_2$), filters its contents by some criteria ($f_1$), and produces the results in Arrow format ($f_3$).
Parquet is a columnar storage format that splits a table into row groups and stores metadata about this split alongside the data, whereas Arrow is a columnar in-memory format~\cite{parquetspec,arrowspec}.
This query pattern is very common in data lakes, which often store their tables as Parquet files~\cite{zeng2023columnar,armbrust2021lakehouse}.
We will discuss this example in more detail shortly.

For now, the example already exposes at least three limitations of the standard.
First, an offloaded function cannot independently load the data it requires.
Only the host can transfer pages into device memory.
Because processing Parquet may require loading different batches of pages, any function that controls the loading of data (\textit{e.g.}, $f_2$) remains on the host.
The offload for typical query fragments, therefore, is only partial.

The second limitation is the additional data flow that offloading creates within the device.
A conventional device already has a data flow.
For reads, the Storage Controller (SC) moves a page from flash to device memory, and later the Host Interface Controller (HIC) reads that page during its transfer to the host~\cite{kwak2020cosmos}.
Because an offload cannot process the page during this transit, the device must bring the page to each offloaded function as a new flow.
This second flow creates additional accesses to device memory, as Figure~\ref{fig:flows}(a) shows.
This, in turn, reduces available memory bandwidth.

The last limitation brought by the standard is that it says little about the computational support offloads require.
Conventional devices deploy embedded CPU cores to run the Firmware (FW).
A natural way to run offloaded functions has been to co-opt some of the cores' capacity for user programs.
These embedded cores, however, are not as powerful as the host CPU cores on which the offloaded functions would have run.
One can therefore expect that the offloaded function may take longer to compute on the device.

Taken together, the three limitations make it unlikely that data-intensive offloads see any performance benefit.
To confirm this suspicion, we investigated in another work how offloading a more traditional relational workload, which is arguably computationally simpler than processing Parquet data, would behave~\cite{krause2026delilah}.
The study, which involved building a computational SSD based on the standards, confirmed each of the issues above.
In practice,  only a query that had a high filtering power benefited from moving the filter to the device.
Even then, the improvement was only marginal.
These limited gains may help explain the lack of commercial support for standard computational devices.

In this paper, we argue that a different computational storage model, along with a supporting architecture, is needed.
The model we suggest centers on computational flows, which carry data, not necessarily as pages, across computations and into host memory.
The device links these flows without host intervention (limitation~\#1), so it can traverse metadata or indices itself and build the structures the host expects without a command per block.
Flows also process data in a streaming fashion, attenuating memory bandwidth pressure (limitation \#2).
Figure~\ref{fig:flows}(b) depicts how the Parquet-to-Arrow fragment would run on our device.
This storage model, however, requires an SSD with the proper infrastructure.

We therefore focus on an SSD architecture that supports this model efficiently (limitation \#3).
\textit{Our main insight is that the natural data path of an SSD already presents almost all the sites to which user computations may wish to be attached, if the sites were equipped with some additional capabilities.}
The main capability is programmability.
Given these multiple offload sites, we call this SSD design the Multi-site Architecture for Computational SSDs (MACS).

Thanks to its sites' programmability, a MACS computational device is, by default, a traditional NVMe device.
Each programmable site runs local programs that implement the default page forwarding that the site would perform in a conventional SSD.
\textit{An application, however, can enhance an existing program or swap it entirely, so that the site processes the data in transit.}
In Figure~\ref{fig:flows}(b), $f_1$ and $f_3$ attach to the existing flow by modifying the programs of two sites, FL and DMA.
The control function $f_2$ runs at a third site, AGG, and coordinates them from inside the device.

In summary, our contributions are as follows.
\begin{itemize}
\item We propose an architecture for computational SSDs based on the specialization of four different sites.
\item For each site, we identify the bandwidth requirements and motivating examples that require computational capacity.
\item We provide initial designs for all the sites and report our early experience building them.
\item We outline a research agenda for these devices, including prototyping methods, required programming abstractions, and paths to standardization.
\end{itemize}

\section{Background and Motivation}
\label{sec:background}

We begin by discussing the Parquet query fragment further, as it illustrates some challenges of data-intensive system offloads.
We then present the organization of a typical SSD in enough detail to show where MACS sees opportunities for programmable sites.
Finally, we discuss how a site can obtain enough computational capacity to keep pace with the data it receives.

\subsection{Motivating Example}
\label{ssec:example}

Intuitively, an application whose output is significantly smaller than its input is a good candidate for offloads.
If it runs on the device, its input data never needs to reach the host.
Running these offloads, however, is far from trivial.
The reason is that a  storage engine does not store data as a simple sequence of values.
It packs values into pages and stores metadata needed to locate them.
A filter offload must therefore parse each page as the storage engine does before testing any values.
It must then pack the matching values into pages the storage engine (running on the host) can read.

Widely used open formats such as Parquet make this parsing more complex.
Their pages encode and compress values, and a file contains a metadata footer with indices to the data blocks and statistics about the values they contain.
This complexity becomes clear even in a simple query.
Consider in more detail the Parquet query we discussed above, which selects the values of column $b$ where column $a$ equals 20.
Assume that, as is often the case, the application expects the result in another format, such as an Arrow record batch.

\begin{figure}[!h]
  \centering
  \includegraphics[width=\columnwidth]{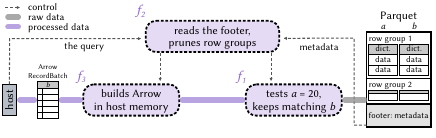}
  \caption{Filtering Parquet data and delivering it as Arrow. Function $f_2$ reads the metadata and directs $f_1$ and $f_3$, which process the data on its way to the host.}
  \label{fig:trace}
\end{figure}

We now follow the three functions of this query in Figure~\ref{fig:trace}.
Function $f_2$ reads the file footer and page index.
It therefore controls which pages the other functions process.
Row-group statistics identify groups that cannot contain a match, allowing $f_2$ to skip them.
The footer may also indicate that, for instance, column $a$ is compressed and uses dictionary encoding.
Therefore,  function $f_1$ must decompress column $a$, decode its dictionary page, and find the index corresponding to 20.
The function $f_1$ can co-scan the pages in column $b$, retaining only those values whose corresponding index in $a$ matches.
Finally, function $f_3$ writes the matching values of $b$ to Arrow buffers in host memory.

To effectively run an offload of this level of complexity, a computational device needs to allow these functions to attach to the natural data flow.
It must also provide enough computational capacity for these functions to process the data as fast as the flash packages produce it.

\subsection{SSD Organization}
\label{ssec:organization}

A typical SSD controller, shown in Figure~\ref{fig:flows}(a), consists primarily of hardware designed to transfer pages efficiently and reliably.
The hardware is heterogeneous because reading pages from the flash packages that store the data, transferring these pages to the host over PCIe, and coordinating the two operations each require a different kind of hardware.
This heterogeneity therefore creates sites on the device that are organized differently.
By understanding these sites, we can discuss the opportunities each presents.
We approach them from the point of view of a read operation.
We do so without loss of generality, as a write follows largely the same path in the opposite direction.

\noindent\textbf{Storage controller.}
The first site in the SSD data path communicates with the flash packages to read and write pages.
This site is the SC, the rightmost box of the device in Figure~\ref{fig:flows}(a).
The key role of this site is to control the (passive) flash memory chips.
These chips produce data in fixed-size pages and are notorious for frequent bit flips.
Much of the hardware at this site therefore corrects errors as each page is read.
This correction takes place while the page streams through the site.
Because it performs only this operation, this hardware is called fixed-function hardware.

A page reaches this site before it is stored in device memory.
A computation that works on one page at a time could run here as the page streams through the site, just as error correction does.
Function $f_1$ is such a computation, because it decompresses and decodes each page it reads.
Running $f_1$ at this site would thus process the data without new hops to memory.
The site's fixed-function hardware, however, would have to be extended to support it.

\noindent\textbf{Interconnect.}
A page read from a flash package eventually reaches the device’s memory.
Part of this transfer takes place at a site that we omitted from Figure~\ref{fig:flows}(a) for simplicity.
This site consists of channels, which are shared buses connecting several flash packages together.
Channels leverage the fact that flash packages do not always produce a continuous flow of data and therefore can share an interconnect to memory.

Channels transfer pages as they are delivered by the flash packages.
Some computations, however, would benefit from breaking pages apart before they reach memory.
For instance, the pages of a table stored in row-oriented format may be broken down into values and reassembled in column-oriented format.
Similarly, an operation may need to scatter or gather the values of a page in an order other than the one in which they are stored.
Replacing fixed channels with a more flexible interconnect that can carry page fragments therefore turns this part of the data path into another potential site for offloads.

\noindent\textbf{Host interface controller.}
From the device’s memory, the page reaches the host through the HIC, shown as the leftmost box in Figure~\ref{fig:flows}(a).
The HIC writes the page directly to host memory, without intervention by the host processor.
This transfer is known as direct memory access (DMA).
To perform DMA, the HIC must know which pages the host requires and where to write them.
The host supplies this information through a standardized data structure in its own memory, called a submission queue.
Each queue entry describes the data to be read and the host memory region that will receive it.
Once again, the standard only supports transferring entire pages.

Applications, however, often need their data in a different form.
In our example, $f_3$ delivers the matching values of $b$ in the Arrow format.
An Arrow column spreads its contents over several buffers, such as one for the values and one that marks missing values.
Filling these buffers requires writing different parts of a page to different places in host memory.
An HIC extended to transfer page fragments can assemble data structures in memory on behalf of the host.
The HIC is therefore a third potential site for processing.

\noindent\textbf{Firmware.}
The firmware, shown as the middle box in Figure~\ref{fig:flows}(a), coordinates the three sites described so far.
It is central to the device's operation.
It determines which pages a read involves, where they are located, and when the SC fetches them.
It also determines when results are ready to be transferred to the host via the HIC.
These decisions depend on substantial state, such as the page mapping table of the Flash Translation Layer (FTL), which translates each page's logical address into its physical location in flash.
The logic on this site, however, is usually implemented in software.

The firmware therefore relies on a few embedded cores and on device memory to hold its state.
This makes reprogramming the firmware technically possible on a per-application basis.
In our example, $f_2$ reads the Parquet footer and acts as a coordinator for the other offloads.
Running $f_2$ on the firmware would keep these decisions inside the device.
The firmware is therefore a fourth potential site for processing.

\begin{figure*}[t]
  \centering
  \captionsetup{skip=6pt}
  \includegraphics[width=\textwidth]{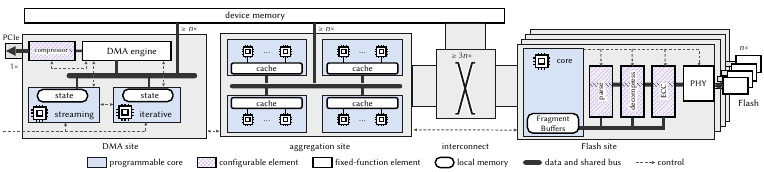}
  \caption{The MACS architecture.
A simplified view of the four sites of Figure~\ref{fig:flows}(b), expanded along the read path, with bandwidths relative to PCIe (1$\times$) and $n$ the factor by which flash bandwidth exceeds it.
The Flash, Aggregation, and DMA sites have cores that run software suited to their tasks, and the Flash and DMA sites add accelerators that their cores control, some of which the figure shows.
The default NVMe flow takes pages from the Flash sites through the interconnect and device memory to the DMA site.
Other flows can detour through the Aggregation site for stateful processing, exchange data among Flash sites, or circulate between device memory and the Aggregation site without reaching the host.}
  \label{fig:sites}
  \vspace{-3pt}
\end{figure*}

\subsection{Computational Capacity}
\label{ssec:comp_cap}

Identifying where application offloads can run is only part of the challenge.
Efficient execution also requires adequate computational capacity.
A site has adequate capacity when it processes data at least as fast as the data passes through it.
Otherwise, an offload slows down the very flow to which it is attached.
MACS provides this capacity through two complementary approaches.

\noindent\textbf{Fixed-function hardware.}
A simple way to add computational capacity to a device is to build a specific circuit for a given function.
One example is the SC's error-correction hardware.
It is a specialized circuit that implements a particular algorithm.
The technique scales well beyond a single function, to the point that entire devices can be built using it.
Researchers have, for instance, built Parquet manipulation devices this way, both on an FPGA~\cite{kwon2026parquet} and on a network card~\cite{dann2026oasis}.
These circuits can be configured (\textit{e.g.}, to select which columns to read), but they can only perform the functions for which they were designed.
MACS resorts to some very specific fixed-function circuits, but the intent of the architecture is to be generic.
Generality requires programmability.

\noindent\textbf{Customized RISC-V cores.}
Programmable cores offer flexibility, while fixed-function hardware can deliver higher performance on specific tasks.
A core can combine these advantages by incorporating specialized hardware and exposing it to software through custom instructions.
RISC-V’s open instruction set architecture supports this approach~\cite{asanovic2014riscv,hennessy2019golden}, and existing implementations can be modified to add such capabilities without designing a CPU from scratch~\cite{zaruba2019cva6,gautschi2017ri5cy}.
Accelerator designers can exploit this flexibility through a range of techniques~\cite{lerner2025chorysd41}.
For instance, a core can make the control decisions of a computation, while an accelerator attached to it processes the data itself.

\section{MACS Architecture Overview}\label{sec:arch}

MACS is a heterogeneous architecture designed from the ground up for computational storage.
Its organization reflects the distinct roles that each site plays in the data flow from flash to host.
Figure~\ref{fig:sites} depicts the architecture by expanding each site of Figure~\ref{fig:flows}(b) to show its internal organization.
Following the data from flash to the host, these are the Flash (FL), Interconnect (IC), Aggregation (AGG), and DMA sites.
The Flash and Interconnect sites perform the role of a conventional device’s Storage Controller, but with greater flexibility.
The Aggregation site offers a different approach to the functions traditionally handled by the firmware.
Lastly, the DMA site oversees interaction with the host, but differs from conventional Host Interface Controllers in how it does so.

A common trait of these sites is their programmability.
More than that, software drives each site to a large extent.
The Flash, Aggregation, and DMA sites are built around RISC-V cores sized and adapted to their roles.
The cores mainly perform control, commanding the movement of data through the device, while auxiliary units carry out the movement and the associated operations.
In the Aggregation site, however, the cores were chosen so as to also be able to process the data themselves.
The Interconnect is the only site without such cores.
It is a Network-on-Chip (NoC), a type of embedded network router~\cite{demicheli2006noc}.

Programmability gives the device considerable flexibility.
By design, the device can run conventional forwarding programs on each of the sites, which will make it behave like a traditional NVMe device.
From the perspective of software and operating systems, such a MACS device would be like any other closed, fixed-function SSD.
Our previous studies indicate that software-driven sites deliver adequate performance (\textit{e.g.},~\cite{park2024babol}).
We expect the core specializations to keep MACS competitive, even as each new generation of PCIe brings higher bandwidth.

Naturally, MACS becomes more interesting when its default programs are replaced with specialized ones.
These programs can compute on the data and selectively forward it.
Table~\ref{tab:sites} suggests some use cases for each site.
We expect these offloads to outperform host processing, something that standard computational devices have so far failed to achieve.

The reason is two-fold.
First, MACS can perform several types of computation at I/O speed.
In other words, the architecture is designed to allow computations to push data at the speed it is produced by flash, therefore diluting the cost of compute in the cost of the I/O.
To support this, MACS resorts to numerous mechanisms, including fixed-function hardware units for demanding tasks such as parsing and compression.
These units are configurable, though not fully programmable.
Software can, however, flexibly integrate these units into the data flow.

The second reason we expect performance improvements is that, in MACS, computational flows are the data flows.
Data need not be diverted to separate computational sites.
We therefore do not expect offloads to increase memory accesses.
However, we expect and encourage offloads that consume more bandwidth internally than externally.
In our Parquet query-fragment example, early filtering ($f_1$) discards data in flight, so reading flash faster than PCIe lets selective scans exceed the host link rate.
Once moved to the device, the control function ($f_2$) also reads file footers internally to direct $f_1$ and format conversion ($f_3$) without taxing PCIe.
Other examples that could introduce additional flows into the device include in-device LSM compaction~\cite{luo2020lsm,picoli2019lsm,shim2027flax}, ``vacuum'' for MVCC-based storage~\cite{stonebraker1987postgres}, and instant recovery techniques~\cite{sauer2018fineline}, to cite a few.

To support both early data reduction and additional flows, MACS overprovisions its internal bandwidth.
In conventional devices, front-end bandwidth, as determined by the number of PCIe lanes, roughly matches the combined bandwidth of the flash packages.
This reflects their pass-through nature, given that they essentially move pages between flash and the host.
Back-end bandwidth beyond what the host link can absorb would go unused, so there is little reason to provision it.
Figure~\ref{fig:sites} shows that MACS’s internal bandwidths are \textit{higher} than its external bandwidths.
We dimension them relative to the front-end bandwidth, which is set to 1$\times$.
MACS’s back end can exceed the bandwidth the host can absorb by a factor of $n$, and each site has at least $n\times$ the bandwidth to memory.
The interconnect joins the Flash sites, the Aggregation site, and device memory, each at $n\times$, so its cross-bandwidth is at least $3n\times$.
This design lets selective scans outpace PCIe and absorbs internal flows while sustaining full front-end bandwidth.

\begin{table*}[t]
  \centering
  \small
  \setlength{\tabcolsep}{4pt}
  \begin{tabular}{@{}p{0.08\textwidth}p{0.165\textwidth}p{0.12\textwidth}p{0.312\textwidth}p{0.26\textwidth}@{}}
  \toprule
  \centering Site & \centering Classic Use & \centering Primary Offload & \centering Other Offloads & \centering Hardware Considered \tabularnewline
  \midrule
  \raggedleft Flash & \raggedright low-level scheduling, ECC & \raggedright early data filtering & \raggedright early decompression, data masking, page decoding, checksums & \raggedright ECC unit, parser hard block, de/compressor block, simple processor \tabularnewline
  \cmidrule{2-5}
  \raggedleft Interconnect & \raggedright multiplex access to flash & \raggedright data transposition & \raggedright scatter/gather, simple data reorganization, systolic computations & \raggedright crossbar with buffered cross-points, optionally, small PEs in the cross-points \tabularnewline
  \cmidrule{2-5}
  \raggedleft Aggregation & \raggedright FTL/staging area, command management & \raggedright indexing data & \raggedright stateful streaming computations, hash tables and joins, grouping, sorting, sketches, pointer chasing & \raggedright clustered processors, caches and DRAM \tabularnewline
  \cmidrule{2-5}
  \raggedleft DMA & \raggedright NVMe front end & \raggedright format conversion & \raggedright data de/serialization, scatter into host buffers & \raggedright iterative and streaming cores, DMA engine, de/compressor \tabularnewline
  \bottomrule
  \end{tabular}
  \caption{Summary of functionality and hardware support for a MACS device's different programmable sites.}
  \label{tab:sites}
  \vspace{-3mm}
\end{table*}

\section{Site Design}\label{sec:sites}

This section describes each site in turn, following the data from flash to the host.
For each site, we first present examples of offloads it can host to show that programming the site is worthwhile.
We then characterize the data flow the site handles, because its rate determines how fast these offloads must run.
Finally, we describe hardware that sustains this rate, to show that the site can be built.

\subsection{Flash Site}
\label{sec:flash}

Unlike a conventional device, which simply transfers data across the NAND boundary,
our Flash site can compute over each page as it passes through. It is
the first site on a read data path and operates at the rate of a single flash package.
We refer to the pages it handles as packets because, although they lack headers, they are produced in a manner similar to network packets.

\noindent\textbf{Examples.} The Parquet query fragment in Figure~\ref{fig:trace}
demonstrates how this site combines early data filtering with early page
decompression. As the primary offload for the Flash site, early data
filtering evaluates predicates on passing packets to discard non-matching
records before they cross into the interconnect. Database scans and predicate
pushdown techniques can use this early filtering to cut downstream
data movement. Other offloads expand this model through data masking and
inline element transformations. Data masking enforces security policies by
redacting or dropping unauthorized packets directly at the Flash site
boundary. Inline element transformations modify packet contents in flight,
extending beyond page decompression to diverse compression
formats and to the dequantization of neural network weights. All these offloads share
minimal state across packets, which allows them to keep pace with the raw
flow from the flash package.

\noindent\textbf{Data Flow Characteristics.} Flash packages follow the ONFI
standard and transfer data through an 8-bit interface, with speeds reaching
3.6~GT/s in shipping packages. Therefore, a typical 16~KB flash page
results in a packet inter-arrival time of 4.55~$\mu$s. Many flash packages support two
independent channels, so the combined rate is one packet every
2.275~$\mu$s.

Single reads do not produce a steady stream, since the read time ($t_R$ in
the standard) exceeds the transfer time. Multiplane reads, however, can deliver
up to 7.2~GB/s across both channels on modern six-plane packages.
A device with four such packages thus has a back-end throughput of 28.8~GB/s, about twice the 14~GB/s of a PCIe Gen5 $\times$4 link.

\noindent\textbf{Hardware.} We place a low-frequency CPU at this site, augmented
with specialized hardware units for per-packet processing. An ONFI flash
controller fetches the packet, and an error correction (ECC) unit immediately
corrects bit errors so that all subsequent operations work on clean data, as
shown in Figure~\ref{fig:sites}. Because the low-frequency CPU lacks cycles to
inspect raw bytes, co-designed hardware blocks handle tasks such as field
parsing and page decompression in either order, exposing extracted fields to the CPU via registers. Processing relies on
minimal, packet-bounded state, with local SRAM holding small sliding
windows and the state the CPU uses for low-level scheduling~\cite{park2024babol}. We call an ECC unit, a flash controller, and a package together a stick, and a single low-frequency CPU can serve multiple sticks.

\subsection{Interconnect}
\label{sec:interconnect}

The interconnect site reorganizes data as it moves through the device, and it
opens a path across Flash sites that a conventional device does not have. It
receives the packets the Flash sites emit and is provisioned to carry them at
the full media rate.

\noindent\textbf{Examples.} In our running example, the interconnect simply
forwards data, showing that offloads need not engage every site. When active,
it can reorganize data across Flash sites on the fly, so that it reaches memory in the layout an application needs. For instance, HTAP engines convert row records
into columnar layouts, query engines re-partition streams for joins, and
document stores project sparse attributes into dense arrays. Beyond data
reorganization, embedding small processing elements at the cross-points
enables systolic computations directly on crossing data streams. Rather than
leaving the host to pull raw data over PCIe and rearrange it in main memory,
the interconnect performs this restructuring inside the device,
eliminating extra transfers and copies.

\noindent\textbf{Data Flow Characteristics.} A single packet arriving at the
interconnect can be broken into fragments and routed to different
destinations, including other Flash sites. These scatter-gather operations can
be configured or driven by CPUs at the Flash site, the Aggregation site, or
both working in tandem. The resulting per-port flow rates depend heavily on fragment
granularity. Routing 16~KB packets requires 0.44 million decisions
per second, 256-byte fragments require 28 million, and 8-byte values require
900 million. While the CPUs at either site can handle coarse routing decisions, fine-grained scattering quickly exceeds their cycle budgets, requiring dedicated routing support in the interconnect hardware.

\noindent\textbf{Hardware.} The interconnect routes data fragments based on
content, using tags or broadcast masks set by CPUs at the Flash or
Aggregation sites. We are currently considering a crossbar whose ports meet at buffered cross-points.
As Figure~\ref{fig:sites} shows, these ports face the Flash sites, the Aggregation site, and device memory.
At 225~MHz, a
32-byte wide port carries 7.2~GB/s, the rate of a Flash site. The depth of
the cross-point FIFOs sets the maximum single-pass payload size, and a few
kilobytes per cross-point keep total memory well under a megabyte. The
cross-points can also host the small processing elements that perform
systolic operations on the streams that cross them.

\subsection{Aggregation Site}
\label{sec:aggregation}

The flows the interconnect delivers meet at this site, the first fully
stateful point on the path. A conventional device uses this point to stage data
and to hold FTL state. Commands to the device trigger lookups in this state, \textit{e.g.}, a
logical-to-physical page address conversion. In our device, we generalize this
notion of a stateful operation beyond what is needed for the FTL.

\noindent\textbf{Examples.} Beyond hosting FTL state, the Aggregation site serves
two primary roles, directing data-path execution and maintaining
application-level state. It acts as the control plane in our Parquet example,
parsing footers, pruning row groups via statistics, and coordinating
downstream reads. For stateful offloads, the site uses device memory to
host custom index structures on behalf of applications. For instance, it can
resolve NVMe key-value mappings, traverse graph topologies, or
steer vector similarity searches. These workloads decompose into independent,
memory-bound lookups and updates, making them an ideal fit for clusters of cores that process requests in parallel.

\noindent\textbf{Data Flow Characteristics.} Positioned between the back end and
front end, the Aggregation site must sustain throughput requirements from
both sides. From the Flash side, millions of fragments arrive per second,
each requiring a stateful lookup or update rather than a simple routing
decision. From the host side, a PCIe Gen5 $\times$4 link delivers 14~GB/s,
translating to roughly 3.4 million 4~KB requests per second, or one every
0.29~$\mu$s. These combined rates force the site to finish each operation
within a few microseconds. Because processing here is stateful, operations
can keep data in DRAM and incur memory round-trips, accommodating more complex
logic than purely streaming sites.

\noindent\textbf{Hardware.} As shown in Figure~\ref{fig:sites}, the
Aggregation site has a cluster-based organization of general-purpose RISC-V
cores backed by device memory, a setting increasingly common in modern
controllers. Cores running at 1--2~GHz are grouped into small clusters sharing a cluster-level cache.
This arrangement appears in many RISC-V designs, from the PULP cluster, whose cores share a scratchpad memory~\cite{gautschi2017ri5cy,rossi2017pulpv2}, to the SG2042 processor of the Milk-V Pioneer, which groups its 64 cores in clusters of four that share an L2 cache~\cite{brown2023sg2042}. This local cache arrangement enables fast inter-core communication and
fine-grained pipeline parallelism without global memory bottlenecks.
Replicating these clusters provides the horizontal scalability needed to
handle millions of stateful operations per second and meet link-rate
demands.
In our prototype, a runtime for such clusters sustains over 3.6 million stateful requests per second on 12 SG2042 cores, above the 3.4 million the host link requires.

\subsection{DMA Site}
\label{sec:dma}

Conventional SSDs treat the front end as a fixed NVMe block interface, forcing
the host to spend CPU cycles converting raw blocks into in-memory data
structures. The DMA site, in contrast, implements standard NVMe block movement as only the default program of its cores.
By executing custom programs on these cores, this site constructs and formats host-native structures as data streams across the PCIe link.

\noindent\textbf{Examples.} In our running example, the DMA site completes the
pipeline by writing filtered data directly into host memory already formatted
as an Arrow record batch. On a conventional device, these results would cross PCIe
as raw, NVMe-packed blocks that the host CPU must unpack and
reassemble. The DMA site instead takes on this translation on the host's behalf, performing format conversion and deserialization as data
crosses PCIe. For example, database engines can receive row data already in
their own tuple format, analytics engines can decode Protobuf messages into
in-memory records, and ML frameworks can unpack serialized tensors into
host memory. This turns what used to be a passive memory copy into an active
layout transformation, delivering data structures that host applications can use immediately.

\noindent\textbf{Data Flow Characteristics.} The DMA site operates at the PCIe
interface, steering data movement between the device and the host. For application reads, data flows out of internal device buffers
directly into host memory via PCIe DMA writes. Unlike conventional I/O, in which
data moves in uniform 4~KB blocks, the granularities and target offsets of
these transfers are dictated by the structure of the data being
moved. The resulting flow is a stream of layout-aligned PCIe transfers that
materializes host-native data structures in host memory.

\noindent\textbf{Hardware.} As shown in Figure~\ref{fig:sites}, the DMA site pairs a DMA engine with two kinds of RISC-V cores that compute the next transfer and command the engine, as well as a compressor for applications that want compressed output.
Each core takes a structure description, which is a concise program defining layout, sizes, and pointer chains, along with a base memory address.
An iterative core waits for the data of each transfer to arrive before it determines the next one, which suits structures that require more elaborate parsing.
A streaming core determines the next transfer while the data arrives, which suits structures that can be parsed in a single pass.
In both cases, the device issues memory transfers without host CPU intervention.
An early prototype of the DMA site already sustains 3 million 4~KB IOPS, close to the 3.4 million that a PCIe Gen5 $\times$4 link can deliver, and work to improve it is ongoing.

\section{Discussion}
\label{sec:discussion}

Certain aspects of MACS may raise questions, which we address here.
The first concerns its apparent design complexity.
We provide evidence that commercial devices already contain resources comparable to those of MACS.
The difference is that we devote many of those resources to programmability.
Another concern is cost.
We do not dispute that components such as memory will make the device more expensive.
Instead, we argue that the resources added to the device can significantly reduce costs on the host.
Finally, support for user programs raises the issue of multi-tenancy.
This remains open, but we believe known techniques address it.

\noindent\textbf{Design complexity.}
At first sight, MACS may seem to multiply the processing elements in a device that is already difficult to design and verify.
This view underestimates how many processing elements an SSD controller already contains.
For example, a data-center drive such as the Samsung PM9A3 contains five 32-bit Arm Cortex-R8 cores behind its fixed-function data path~\cite{pm9a3}.
According to the data sheet, the 3.8 TB version consumes 13.5 W during active writes and 10 W during active reads.
Moving data alone does not appear to justify this power consumption, which suggests that many other components contribute to it.
FADU describes another example, a controller that pairs four 64-bit RISC-V cores with a control plane of parallel processing units.
Each unit is dedicated to one stage of a pipeline that processes NVMe commands~\cite{blocksfiles24}.
A patent describes dividing a storage controller's processors into groups, with each group handling one stage of host reads and writes~\cite{us20130262753}.

Commercial SSDs thus already contain these cores, although vendors rarely mention them.
In addition to the firmware cores, evidence suggests that controllers embed small control cores in the logic that drives the PCIe and ONFI interfaces.
Ultimately, MACS does not so much add cores as rethink existing ones and make them available to applications.

The same is true of the accelerators in Table~\ref{tab:sites}.
Error correction is already integrated into every flash controller.
Decompression engines, parsers, and interconnects are off-the-shelf blocks.
Section~\ref{ssec:comp_cap} mentions entire Parquet devices built from fixed-function circuits.
Core customizations, such as stream registers and tightly coupled accelerators, build on existing designs~\cite{ibanez2021nanopu,lerner2025chorysd41}.

The DMA site is the only genuinely new hardware block in MACS.
As described in Section~\ref{sec:dma}, its cores follow a description of the target structure and direct the DMA engine to build that structure, such as an Arrow record batch, in host memory.
Even this site has a precedent in hardware sequencers that drive stand-alone accelerators in high-IOPS devices~\cite{chorys26}.
Such a sequencer issues the register writes required by each task, which would otherwise overwhelm the device's cores.
Whereas a sequencer reads descriptors in a fixed format, the cores of the DMA site run programs.
MACS thus follows the rule that software belongs on the control path, while accelerators handle processing on the data path~\cite{kappa2026}.

Most of MACS's complexity lies not in its hardware but in its system software.
Each site needs a runtime to keep its cores busy at line rate without an operating system.
The device also needs system software to load programs and mediate access to shared state.
Most importantly, applications need an abstraction (the flow) and an intermediate representation that a compiler can translate for each site.
We expect this programming model to be the focus of future research.

\noindent\textbf{Cost.}
As long as conventional SSDs dominate the market, a MACS controller is likely to cost more than a conventional controller.
Comparing the two prices, however, does not capture the full economic value.
Computational storage increases the cost of the storage subsystem, so its benefits must offset that cost elsewhere. These benefits may include reducing data transferred to the host, freeing host cores and memory, or executing hardware-accelerated functions~\cite{krause2026delilah}.
We argue that the appropriate metric is end-to-end resource cost.
For a given workload and throughput, it should measure the reduction in host CPU capacity and memory bandwidth that a provider would need to purchase.

Our running example illustrates the source of these savings.
Without offload, every Parquet page crosses PCIe and is stored in host memory.
The host then reads the page to decompress it, writes the decompressed page, reads it again to evaluate the predicate, and finally writes the surviving values of $b$ to Arrow buffers.
Each step consumes host processing capacity and memory bandwidth, and most steps operate on data that the query eventually discards.
With MACS, the Flash site decompresses and filters the data, while the DMA site writes the surviving values directly to Arrow buffers.
Only the result crosses PCIe, and it is written to host memory once.
This query no longer requires the host cores that decompressed, decoded, and assembled the records, or the memory bandwidth those operations consumed.
Our measurements of standard, host-driven offload support the same conclusion. The benefit of offloading a query came not from processing, but from the data movement it avoided~\cite{krause2026delilah}.
The savings increase as selectivity decreases and compression ratios rise, since both increase the volume of data the host moves unnecessarily.
Because moving data can consume more energy than computation, the same accounting applies to power.

This accounting determines what an evaluation of MACS should report.
In addition to query latency and device throughput, an evaluation should report host CPU time and host memory traffic per query, both with and without offload.
These measurements should be translated into the cores and memory channels provisioned per server.
Cloud providers purchase and power cores and memory channels, so these measures determine whether the device's additional cost is justified.
Because MACS primarily exposes cores already present in the controller, its added cost is lower than for designs that add a separate processor or FPGA to the drive.

\noindent\textbf{Multi-tenancy.}
A cloud SSD is shared among tenants that must not be able to observe or interfere with one another.
The risks increase when a program runs inside the device with access to flash, device memory, and host memory through DMA.
We propose using NVMe namespaces, an isolation mechanism the standard already provides, rather than a new one.
A namespace already isolates a tenant's data by providing a separate logical address space. It is associated with the controllers and data layout and, through virtual functions, with the virtual machines that may access it.

Our approach extends the namespace's scope to govern computation as well as data.
Each namespace loads its own set of MACS programs, which may attach only to that namespace's flows.
Because the Aggregation site translates logical addresses using per-namespace mappings, a control-plane program such as $f_2$ can issue reads only within its tenant's namespace.
The Flash site, in turn, runs a tenant's program only on the pages fetched for that tenant by the Aggregation site.
At the DMA site, the DMA engine writes only to host buffers specified by the tenant's submission queues, with the host IOMMU as an additional constraint.
Device memory is allocated per namespace, as subsystem local memory is~\cite{nvme2023slm}.

Resource limits would apply at the namespace level as well.
The CHORYS management stack expresses a device program's resource consumption in terms of the bandwidth of its attached flows~\cite{chorys26}.
Each namespace would receive a share of each site's bandwidth and of the internal bandwidth surplus. The default NVMe programs would serve namespaces that install no programs of their own.
Because namespaces are central to NVMe, extending their scope offers a path to standardization rather than an obstacle.

\section{Related Work}
\label{sec:related}

This section does not survey computational storage.
\citet{krause2026delilah} provide such a survey, which covers work from early active disks to eBPF offload with NVMe computational programs.
Instead, we position MACS relative to work that treats NVMe SSDs as commodity devices offering a stable performance contract.

\noindent\textbf{Device heterogeneity.}
Computational storage is often described as a way to make a commodity device programmable.
The NVMe interface reinforces this view.
Every NVMe SSD exposes the same command set, queues, and block abstraction, making drives from different vendors appear interchangeable.
Behind this interface, however, the drives are not interchangeable.
Haas et al.\ benchmarked nine data-center SSDs with similar data sheets.
They found substantial performance differences beyond capacity, sequential throughput, and random throughput.
These differences appeared in write amplification, tail latency under load, and skewed, write-intensive workloads~\cite{haas25}.
The choice of SSD has a measurable effect on database system performance.
These differences arise from features hidden behind the interface, such as the firmware and FTL, the amount of DRAM, over-provisioning, write buffering, and garbage collection.
Controller cores also vary in number and type, as the PM9A3 and FADU examples in Section~\ref{sec:discussion} show.
Uniformity belongs to the interface, not to the devices.

Work that exposes SSD internals, or moves them to the host, treats a different component as the commodity.
Baidu's Software-Defined Flash~\cite{sdf} and Open-Channel SSDs~\cite{lightnvm} exposed the device's internal geometry (channels, dies, and blocks) and moved the FTL to the host. Kioxia's Software-Enabled Flash keeps die scheduling in hardware but moves FTL policy to the host~\cite{sef}.
All-flash arrays such as Everpure's DirectFlash go further by eliminating off-the-shelf SSDs.
A single FTL in the array software manages modules of raw NAND~\cite{directflash}.
Research prototypes have also attached raw flash to the network~\cite{corfu} or
FPGAs~\cite{bluedbm}.
In all these designs, the commodity is the NAND package behind its ONFI interface, not the SSD. The layer between the NAND and the host, including the FTL, garbage collection, scheduling, and over-provisioning, is precisely where devices differ.
The industry has largely declined to move this layer to the host. Open-Channel SSDs gave way to Zoned Namespaces~\cite{bjorling2021zns} and Flexible Data Placement~\cite{fdp}, which
keep the FTL in the device and let the host guide data placement.
Only vertically integrated vendors that own the stack have eliminated SSDs.
MACS takes a different approach.
It keeps the controller in the device, where internal bandwidth is available, but opens it to programs site by site rather than treating it as a black box.

The differences among devices have two implications for computational storage.
First, a design that assumes a uniform device with one processor and one memory between the host and flash abstracts away the differences that determine where computation can run at line rate.
Second, a program offloaded to one device may behave or perform differently on
another.
MACS embraces these differences by making the device's internal organization explicit as a set of sites.
Each site has its own data form and rate, and implementations may differ in the sites they include and how they provision them.
The programming model then provides portability through the flow abstraction and an intermediate representation that the compiler lowers to the sites available on a given device.

\noindent\textbf{Performance contracts.}
Hard disks offered a stable performance contract for decades.
Sequential accesses were much faster than random ones, and nearby logical blocks were cheaper to access than distant ones~\cite{schlosser04}.
Storage systems, especially database systems, were designed around this contract. SSDs challenged it early.
uFLIP showed that flash devices responded to I/O patterns differently from disks, with substantial variation across devices~\cite{uflip09}.
He et al.\ later proposed rules for applications to obtain good SSD performance.
These included issuing large or concurrent requests, preserving locality, and grouping data by lifetime~\cite{he17}.
Currently, endurance is the only contract that holds across devices.
Drives are rated in drive writes per day or total bytes written under standardized workloads~\cite{jedec2010jesd218}.
Other performance characteristics depend on the device and are not visible in its data sheet~\cite{haas25}.

MACS shifts the focus from a single SSD-wide contract to contracts for individual sites.
These contracts specify the form in which data reaches each site, such as packets, fragments, flows, or host-native structures, and the rate its program must sustain.
A MACS program that respects each site's contract has a performance profile that data system designers can understand.
It follows from the program and the site contracts. Designers need not discover it by benchmarking each device or infer it from conventional wisdom.

The device-specific behaviors that \citet{haas25} expose do not disappear.
Garbage collection, for example, still competes with offloaded programs for bandwidth at the Flash and Aggregation sites.
In MACS, however, the FTL and garbage collection are device programs, not black-box firmware.
Offloads can coordinate with them, and their interference becomes part of each program's performance profile.

\section{Research Agenda}
\label{sec:agenda}

Results from our individual sites give us a strong basis for moving to the next stage of MACS research.
This next stage focuses on three efforts, namely integrated prototyping, the development of a programming model, and standardization.

\begin{figure}[t]
  \centering
  \includegraphics[width=0.7\columnwidth]{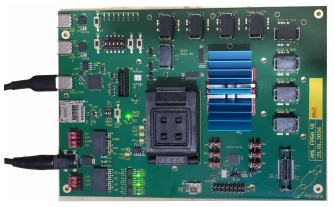}
  \caption{Helvara, the board prototyping a single-stick Flash site and its share of the interconnect. A socketed flash package is next to an FPGA, and MCIO links connect peer boards.}
  \label{fig:helvara}
\end{figure}

\noindent\textbf{Prototypes.}
We have built an individual prototype for each of the four sites.
Prototyping the sites separately lets us address each site's distinct challenges before introducing interactions among them.
Our DMA prototype uses a development board with a 16-lane PCIe Gen5 interface.
Although conventional NVMe devices use four lanes, computational storage devices may benefit from a wider host interface.
The board supports CXL, which can integrate accelerators more closely with the host~\cite{lee2024dbkernels}.
For the Aggregation site, we evaluate multicore RISC-V platforms that execute microsecond-scale dataflow graphs.
Our testbeds include the Milk-V Pioneer with its 64-core SG2042 processor described in Section~\ref{sec:aggregation}, the HiFive Premier P550, and an AMD/Xilinx U55C FPGA, which pairs MicroBlaze-V soft cores with an NVMe target controller.
On these platforms, we run $\kappa$, an operating-system-free runtime that schedules task graphs over statically allocated memory~\cite{kappa2026}.
For a single-stick Flash site and its share of the interconnect, we developed a custom board, Helvara, shown in Figure~\ref{fig:helvara}.
The board pairs a socketed ONFI flash package with an FPGA.
Specialized logic units and soft-core processors handle low-level flash scheduling, ECC, and packet parsing.
MCIO links connect peer boards, allowing us to test a distributed interconnect topology.

The next phase is to integrate selected components from each site into a single, working platform.
For each site, we will choose components that demonstrate the benefits of its offloads.
Here, integration means connecting the sites so they can communicate and work together.
The platform will remain modular because MACS is not intended to be a single, fixed device.
This modularity will let applications use different configurations and sizes of each site, according to their needs.

One target workload for the integrated platform is the Parquet-to-Arrow example described in Section~\ref{ssec:example}.
Another representative class consists of applications that issue I/O commands heavily.
Under NVMe, the host must describe every block it transfers, a requirement that recent work finds burdensome~\cite{jasny2026iouring}.
If programmed to traverse an application's data structures, the DMA site could locate the required blocks itself, leaving the host only to initiate the I/O.
The same approach could apply when a GPU acts as the host, relieving it of issuing I/O commands as well.

\noindent\textbf{Programming model.}
A MACS device is a heterogeneous system, and programming it requires decoupling application design from individual site architectures.
Rather than writing site-specific code, a developer should express computations against a single device-scale abstraction.
We have not yet settled on how developers should express these computations.
Still, we do not believe that translating such code into site instructions can be done as a single step.

This motivates our focus on an intermediate language for representing flows.
We call this language \textit{pflow}.
Pflow is more abstract than individual sites, but remains too low-level for programmers to write by hand.
We envision lowering a kernel written in a high-level language into a pflow representation.
A second lowering stage could then assign portions of the computation to suitable sites and generate the corresponding site-specific code.
This approach is analogous to CUDA, where programmers write kernels that are compiled into PTX and then into SASS, the native instruction set of a specific GPU.

At runtime, system software deploys programs and coordinates their execution across physical sites.
Our $\kappa$ runtime is a first step toward this functionality.
It must load code dynamically at each site, manage local memory, and coordinate asynchronous data transfers between neighboring sites.
We ask whether a single operating-system-like runtime can unify these heterogeneous sites and how such a runtime can execute inter-site flows with sub-microsecond scheduling overhead.

\noindent\textbf{Standardization.}
MACS departs from the computational storage model that NVMe currently defines.
As the introduction showed, that model allows only the host to load data and runs each offloaded program on a single target inside the device.
MACS lets programs issue their own reads and attaches programs to sites along the existing data flow.
Standardizing MACS therefore means extending the model in both of these respects.
As a first step, Section~\ref{sec:discussion} proposed extending the scope of namespaces to computation.
Extending the model also raises a question of portability.
MACS devices will differ in the sites they include and how they provision them, yet a program should run across device generations and vendors.

Programmable network switches face a similar portability problem.
The P4 language describes packet processing independently of any particular switch~\cite{bosshart2014p4}.
The companion Portable Switch Architecture specification describes the programmable blocks exposed by a conforming switch~\cite{p4psa}.
Together, these let a program run on switches from different vendors.
We believe MACS needs the same two pieces.
Pflow could serve as the language.
The architecture model would describe the sites of a device and their resources, and thus the computations the device can support. 
The open question is what the model must capture to let a compiler place each part of a flow on a suitable site.

\section{Conclusion}\label{sec:conclusion}

For over two decades, academia and industry have attempted to build computational storage devices, yet broad adoption remains elusive.
We believe the main obstacle has been architectural.
Prior designs add processing at a single site and leave the rest of the device as it is.
MACS instead makes several sites along the SSD's data path programmable.
By default, the sites are programmed to work as a traditional NVMe SSD.
An application can replace the program at any site, so that the site processes data in transit on its behalf.
We believe MACS creates new opportunities to explore the potential of computational storage devices.
We encourage the data systems community to join us in this effort.

\begin{acks}
This work was supported by the European Union \euflag{} under the grant CHORYS (Grant agreement ID: 101189551).
The views and opinions expressed are those of the author(s) only and do not necessarily reflect those of the European Union or the European Health and Digital Executive Agency.
Neither the European Union nor the granting authority can be held responsible for them.
\end{acks}

\bibliographystyle{ACM-Reference-Format}
\bibliography{main}

\end{document}